\documentclass[12pt]{article}
\usepackage[a4paper,left=30mm,right=20mm,top=20mm,bottom=20mm]{geometry}

\newcommand{\bea}{\begin{eqnarray}}
\newcommand{\eea}{\end{eqnarray}}
\newcommand{\be}{\begin{equation}}
\newcommand{\ee}{\end{equation}}

\usepackage{bm}
\usepackage{epsfig}
\usepackage{amssymb}
\usepackage{amsmath}
\usepackage{rotating}
\usepackage{xcolor}

\begin{document}

\setlength{\arraycolsep}{0.5mm}

\title{On $\alpha_s$ from hadron multiplicities
}
  \author{A.V.~Kotikov$^{1}$, B.G.~Shaikhatdenov$^{1}$, N.D.~Godlevsky$^{2}$, I.A.~Kotikov$^{2}$\\
    $^{1}$ Joint Institute for Nuclear Research, 141980 Dubna, Russia\\
    $^{2}$ Moscow State University, Faculty of Physics, 119991, Moscow, Russia
}

\maketitle

\begin{abstract}
  The results of our recent work (see arXiv:2610.2135[hep-ph]), 
in which we studied the first Mellin moments of the quark and gluon fragmentation functions $D_{q,g}(\mu^2)$,
are presented. These moments correspond to the average multiplicities of hadrons in jets initiated by quarks 
and gluons, respectively.
A strong dependence of the results on the jet radius $R$ is found.
Good agreement is found between our predictions and the experimental values 
obtained from the world data on $D_{q,g}(\mu^2)$ for charged hadrons produced in $e^+e^-$ annihilation. 
For the commonly used jet radius $R=0.4$, we obtain the following value of the strong coupling constant:
$\alpha_s^{(5)}(M_Z)=0.1177\genfrac{}{}{0pt}{}{+0.0027}{-0.0025}$.

\end{abstract}

\section{Introduction}
The study of inclusive single-hadron production in QCD \cite{Bjorken:1969ja} involves fragmentation 
functions $D_a(x,\mu^2)$, where $a=q,g$ and $\mu$ is the factorization scale.
Their dependence on $\mu^2$ is governed by the time-like Dokshitzer-Gribov-Lipatov-Altarelli-Parisi (DGLAP) 
evolution equations \cite{Gribov:1972ri,Dokshitzer:1977sg}.

The DGLAP equations can be solved analytically in Mellin space, where convolutions are converted into products. 
The Mellin moments are defined as
$D_a(n,\mu^2)=\int dx\,x^{n-1}D_a(x,\mu^2)$  $(n=1,2,\ldots)$,
\begin{equation}
\frac{\mu^2d}{d\mu^2}\, D_a(N,\mu^2)\,=\,\sum_{b=q,g}\, P_{ab}(N) D_b(N,\mu^2)
\label{apR}
\end{equation}
where $P_{ab}(N)$ are the anomalous dimensions, and $D_q\sim D_s$, 
with $D_s$ denoting the quark-singlet component. (The non-singlet component can be neglected in the present study.)

In this short report, we present the main results of our recent work \cite{Kotikov:2026meu}, in which
we studied the first Mellin moment, $D_a(\mu^2)\equiv D_a(1,\mu^2)$ (hereafter, $a=s,g$),
which corresponds to the average hadron multiplicity $\langle n_h\rangle_a$ in jets initiated by parton $a$.
A database of measurements of $\langle n_h\rangle_q$, $\langle n_h\rangle_g$, and their ratio
$r=\langle n_h\rangle_g/\langle n_h\rangle_q$ for charged hadrons $h$ in $e^+e^-$ annihilation 
is now available over a wide range of center-of-mass energies, $\sqrt{s}=10$--$209$ GeV 
(see~\cite{Bolzoni:2013rsa} and references therein).
The study of $D_a$ has a long history: the leading-order (LO) value of $r = C^{-1}=C_A/C_F$, 
where the color factors are $C_F=4/3$ and $C_A=3$, was established five decades ago~\cite{Brodsky:1976mg}.

The $\mu^2$ dependence of $D_a$ cannot be described at any fixed order in perturbation theory 
because the quantities $P_{ab}\equiv P_{ab}(1)$ are ill-defined and require resummation. 
that are carried out at leading-logarithmic (LL) \cite{Mueller:1981ex}, 
next-to-leading-logarithmic (NLL) \cite{Vogt:2011jv}, 
and next-to-next-to-leading-logarithmic (NNLL) accuracy \cite{Kom:2012hd}.

In \cite{Kniehl:2017fix} (see also \cite{Kniehl:2017oat}), a previously unknown relation between 
the NNLL-resummed expressions for $P_{ab}$ was discovered.
Its existence in QCD is remarkable and interesting because a similar relation is known to hold 
in supersymmetric QCD, where $C=1$ \cite{Dokshitzer:1977sg,Kom:2012hd}.
This relation makes it possible to solve the DGLAP equations exactly (see below).
Moreover, it leads to probabilistic properties (see \cite{Kotikov:2020ukv}) for appropriately rescaled 
parton-jet multiplicities, obtained from the standard multiplicities by factoring out the quark 
and gluon ``color charges'' $C_F$ and $C_A$, respectively.

\section{Approach}

The starting point of our study is Eq.~(\ref{apR}) for $N=1$ with NNLL resummation.
We have \cite{Kom:2012hd}
\begin{eqnarray}
P_{aa}&=&\gamma_0(\delta_{ag} + K_{a}^{(1)} \gamma_0 
+ K_{a}^{(2)}  \gamma_0^2) ,~~
P_{gq}=
C (P_{gg} +A),~~
P_{qg} =
C^{-1} (P_{qq} +A) ,
\label{NNLL}
\end{eqnarray}
with $\mathcal{O}(\gamma_0^3)$ accuracy.
Here $\gamma_0=\sqrt{2C_Aa_s}$, 
$a_s=\alpha_s/(4\pi)$,
$\delta_{ab}$ is the Kronecker symbol, and
\begin{eqnarray}
K_{q}^{(1)} &=& \frac{2}{3} C\varphi,\quad K_{g}^{(1)} =
-\frac{1}{12}[11 +2\varphi (1+6C)],\quad
K_{q}^{(2)} = -\frac{1}{6} C\varphi [17-2\varphi(1-2C)],
\nonumber \\
K_{g}^{(2)} &=& \frac{1193}{288} -2\zeta_2
- \frac{5\varphi}{72}(7-38C)+\frac{\varphi^2}{72}(1-2C)(1-18C),~
A =
K_{q}^{(1)}\gamma_0^2,~
\varphi=\frac{n_f}{C_A},
\label{nllfirstA}
\end{eqnarray}
where $n_f$ is the number of active quark flavors.

From Eq.~(\ref{NNLL}) it can be seen that there is the new relationship \cite{Kniehl:2017fix}
\begin{equation}
C^{-1}P_{gq}-P_{gg}=CP_{qg}-P_{qq},
\label{Basic}
\end{equation}
which is independent of $n_f$.

Using Eq.~(\ref{Basic}), Eq.~(\ref{apR}) at $N=1$ can be solved exactly. Details can be found in
\cite{Kniehl:2017fix}; here, we present only the final results.

After an appropriate diagonalization, the quark and gluon average multiplicities 
can each be decomposed into two components:
\be
D_a=D_a^++D_a^-,~~
D_g^{\pm}=r_{\pm}\,D^{\pm}_q\,,
\label{Da_pm1}
\ee
where
\begin{equation}
\frac{D_q^-(\mu^2)}{D_q^-(\mu_0^2)} =
\exp\!{\left[\int_{\mu_0^2}^{\mu^2}\!\!\!\frac{d\bar{\mu}^2}{\bar{\mu}^2}
\!\left(\frac{C\varphi\beta_0}{3C_A}\gamma_0^3-A\!\right)\!\right]}
= \frac{T_-(\gamma_0(\mu^2))}{T_-(\gamma_0(\mu_0^2))}, ~~
T_-(\gamma_0)=
\gamma_0^{d_-}\exp{\left(-\frac{4}{3}C\varphi \gamma_0\right)}
\label{gensol.-}
\end{equation}
and
\begin{eqnarray}
&&\frac{D_q^+(\mu^2)}{\tilde{D}_q^+(\mu_0^2)}=
\exp{\left[\int_{\mu_0^2}^{\mu^2}\frac{d\bar{\mu}^2}{\bar{\mu}^2}
\gamma_0\Bigl(1+ (2K_{q}^{(1)}+K_{g}^{(1)})
\gamma_0+(K_{q}^{(2)}+K_{g}^{(2)})
\gamma_0^2\Bigr)\right]}
=\frac{T_+(\gamma_0(\mu^2))}{T_+(\gamma_0(\mu_0^2))}, \nonumber \\
&&T_+(\gamma_0)
=\gamma_0^{d_+}\exp{\left[\frac{4C_A}{\beta_0\gamma_0}
-\frac{4C_A}{\beta_0} \left(K_{q}^{(2)}+K_{g}^{(2)}
-b_1\right)\gamma_0\right]},~~\beta_1=\frac{2C_A^2}{3}[17-\varphi(5+3C)],
\label{gensol.+}
\end{eqnarray}
with $d_-=8C_AC\varphi/(3\beta_0)$,
$d_+=-4C_A(2K_{q}^{(1)}+K_{g}^{(1)})/
\beta_0$ and $b_1=\beta_1/(2C_A \beta_0)$.

Note that the `$+$' component contains an inhomogeneous term whose contribution is 
negligible (see \cite{Kniehl:2017fix}); we omit it in the present analysis.

The results for $r_{\pm}$ have the following form~\footnote{The terms $\sim\gamma_0^2$ and $\sim\gamma_0^3$ in $r_+$ are known only
  for $n_f=5$ (see \cite{Capella:1999ms}).
  This leads to the use of $n_f=5$ in fits of the experimental data below.}:
\bea
&&r_+=2.250-4.505\,\gamma_0^2-0.586\,
\gamma_0^3 +\mathcal{O}(\gamma_0^4)~~\mbox{(for $n_f=5$)};
\label{rp}\\
&&r_{-}=\frac{1-\alpha}{\epsilon}
=-\frac{4}{3}\varphi\gamma_0
+\frac{\varphi}{18}[29-2\varphi(5-2C)]\gamma_0^2
+\mathcal{O}(\gamma_0^3).
\label{rm}
\eea

Following \cite{Kniehl:2017fix}, we denote the approximation using Eqs.~(\ref{rp}) and (\ref{rm})
as NNNLO${}_\mathrm{approx}$+NNLL.

Power-law corrections are necessary for a realistic description of the experimental data on
$\langle n_h\rangle_q$ and $\langle n_h\rangle_g$ \cite{Capella:1999ms,Dokshitzer:1992iy}.
Because an earlier description of the experimental data on quark multiplicities 
encountered certain difficulties \cite{Capella:1999ms}, we modify the quark contribution as follows:
\be
D_q\to 
D_q + \frac{A_q}{\mu+\mu_q}
\label{Da1}
\ee
where $\mu_q$ and $A_q$ are free parameters to be determined from the fits to the experimental data.

The form $(\mu+\mu_q)^{-1}$ on the right-hand side of Eq.~(\ref{Da1}) is 
close to the ``massive'' form of higher-twist corrections \cite{Teryaev:2013qba}. 
This form has been successfully applied in recent studies of the polarized Bjorken 
and Gross--Llewellyn Smith sum rules (see \cite{Gabdrakhmanov:2023rjt} 
and \cite{Gabdrakhmanov:2025vxw}, respectively), as well as of the pion--photon transition 
form factor \cite{Zemlyakov:2026rhe}.

For sufficiently large values of $\mu$, the form $(\mu+\mu_q)^{-1}$ can be expanded as a series 
in inverse powers of $\mu^2$.
At lower values of $\mu^2$, this expansion is no longer applicable; however, the form given in Eq.~(\ref{Da1}) 
remains well defined.

The corrections in Eq.~(\ref{Da1}) differ from those in \cite{Kniehl:2017fix}, where corrections were added to the `$+$' component, which gives the dominant contribution at high values of $\mu^2$.
At low values of $\mu^2$, where power-law corrections can be important, both the `$+$' and `$-$' components contribute significantly.
Indeed, including both components in our previous studies \cite{Bolzoni:2013rsa,Bolzoni:2012ii} 
substantially improved the agreement between experimental data and theoretical predictions for quark 
multiplicities, also at relatively high $\mu^2$ values~\footnote{This is completely consistent with similar 
studies of deep-inelastic structure functions in \cite{Kotikov:1998qt}.}.
Power-law corrections are also necessary to obtain good agreement with the experimental data 
at low $\mu^2$ values.

Following Refs.~\cite{Brodsky:1976mg,Aversa:1990uv,Aguilar:2014tka} and the recent 
analysis \cite{Subotic:2026oio}, we choose $\mu^2=R^2Q^2+m_\mathrm{eff}^2$, where $R$ is a jet radius, 
$Q=\sqrt{s}$, and $m_\mathrm{eff}$ is an effective gluon mass.
We pick up $R=0.4$ as a typical value (see the recent paper \cite{Dokshitzer:2025owq} and references therein), 
and also consider the cases with $R=0.2$ and $R=0.6$ for the sake of comparison.
Let us set $m_\mathrm{eff}=m_0=1$~GeV and use $m_\mathrm{eff}^2=\overline{m}^2_\mathrm{eff}(\mu)=m_0^2/[1+(\mu^2/\Lambda_m^2)^\gamma]$, with $\Lambda_m=0.67$~GeV and $\gamma=1.96$, as given in Refs.~\cite{Aguilar:2014tka,Subotic:2026oio}.
The use of $m_\mathrm{eff}$ is important here, since the expansion of $a_s(\mu^2)$ in inverse logarithms 
is not applicable for $\mu^2 \leq 1 \text{ GeV}^2$ \cite{Shaikhatdenov:2009xd}.
An overview of different parametrizations of the effective gluon mass can be found in Ref.~\cite{Deur:2016tte}.

\scriptsize
\begin{table}[t]
\centering 
  \begin{center}
\footnotesize
    \begin{tabular}{|c|c|c|c|c|c|c|}
\hline
$M$ & $D_g(\mu_0^2)$ & $D_q(\mu_0^2)$ & $A_q$ [GeV]& $\mu_q$ [GeV] & $\alpha_s(M_z)$ & $\chi^2/(d.o.f)$ \\
\hline 
\footnotesize
$m_0$ & 23.73$\pm$0.22 & 19.99$\pm$0.44 & -108.04$\pm$19.65 & 13.25$\pm$2.05 & $0.1194\genfrac{}{}{0pt}{}{+0.0028}{-0.0026}$ 
& 1.10 \\
          & (23.81$\pm$0.22) & (18.80$\pm$0.33) & (-33.18$\pm$5.79) & (3.78$\pm$0.69) & ($0.1156\genfrac{}{}{0pt}{}{+0.0019}{-0.0018}$)& (1.20) \\
& [23.74$\pm$0.22] & [19.83$\pm$0.41] & [-180.57$\pm$33.65] & [22.16$\pm$3.39] & [$0.1251\genfrac{}{}{0pt}{}{+0.0020}{-0.0019}$]& [1.05] \\
      \hline
$\overline{m}_{\rm eff}(\mu)$ & 23.73$\pm$0.10 & 19.99$\pm$0.49 & -131.83$\pm$24.31 & 16.13$\pm$2.38 & $0.1159\genfrac{}{}{0pt}{}{+0.0026}{-0.0023}$ 
& 1.07 \\
          & (23.73$\pm$0.10) & (19.92$\pm$0.42) & (-63.7$\pm$11.53) & (7.79$\pm$1.14) & ($0.1053\genfrac{}{}{0pt}{}{+0.0013}{-0.0012}$) & (1.04) \\
& [23.73$\pm$0.22] & [20.00$\pm$0.43] & [-198.01$\pm$36.95] & [24.24$\pm$3.62] & [$0.1233\genfrac{}{}{0pt}{}{+0.0035}{-0.0033}$]& [1.04] \\
\hline
\end{tabular}
\end{center}
\vspace{-0.3cm}
\caption{The fit of initial conditions of $\mu^2$-dependent quark and gluon multiplicities following (\ref{Da_pm1})-
  (\ref{Da1}).
  The results for $R=0.2$ and $R=0.6$ 
  are given in parentheses and square brackets, respectively.
  }
\label{Tab:Ind}
\end{table}
\normalsize

\section{Results}

We now present the results of global comparisons with the available measurements of
$\langle n_h\rangle_q$ and $\langle n_h\rangle_g$ for charged hadrons $h$ in
$e^+e^-$ annihilation, compiled in Ref.~\cite{Bolzoni:2013rsa}.
As in Refs.~\cite{Bolzoni:2013rsa,Kniehl:2017fix}, we choose the reference
scale $Q_0=50$~GeV, which is approximately the midpoint of the range of measured
$\sqrt{s}$ values, and use $n_f=5$ throughout our analysis.

\begin{figure}
  \centering
\includegraphics[scale=0.8,clip]{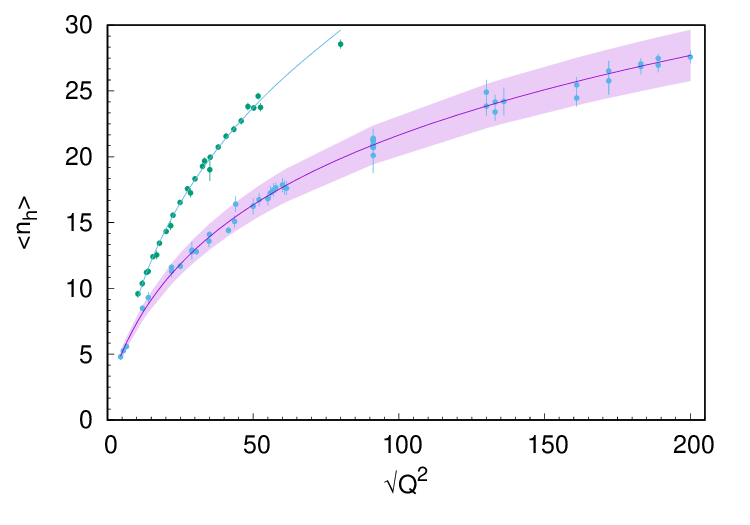}
\vskip -0.5cm
\caption{Comparison between experimental data of $\langle n_h(Q^2)\rangle_q$
(the lower curve) and $\langle n_h(Q^2)\rangle_g$ (the upper curve) and their
$\mathrm{NNNLO}_\mathrm{approx}+\mathrm{NNLL}$ fits.}
\label{fig:n}
\vskip -0.3cm
\end{figure}

As shown in Fig.~1\footnote{In Figs.~1 and 2, $R=0.4$ and the effective gluon mass is $m_\mathrm{eff}^2=\overline{m}^2_\mathrm{eff}(\mu)$.} and Table~1, our fits describe the experimental data very well, yielding $\chi^2/(d.o.f.)\leq 1.1$ in most cases (using the Minuit program \cite{Minuit}).
Table~1 shows that gluon multiplicities are described significantly more accurately than quark multiplicities; the uncertainties in the latter are indicated by the shaded band in Fig.~1.
We also find a strong dependence of $\alpha_s(M_Z^2)$ on the jet radius $R$: smaller (larger) values of $R$ correspond to smaller (larger) values of $\alpha_s(M_Z^2)$. For the widely used value $R=0.4$, our result for $\alpha_s(M_Z^2)$ is in good agreement with the current world average,
$\alpha_s(M_Z^2)=0.1180\pm0.0009$ \cite{ParticleDataGroup:2026mpi}  (for a review see
\cite{dEnterria:2022hzv}).

Averaging the fit parameters obtained for $R=0.4$ and the different choices of the gluon mass $m(\mu)$, 
we obtained the following results in Ref.~\cite{Kotikov:2026meu}:
$\langle n_h(Q_0^2)\rangle_q\equiv D_q(\mu_0^2)+A_q(\mu_0)/(\mu_0+\mu_q)=16.34\pm 1.13$,
$\langle n_h(Q_0^2)\rangle_g\equiv D_g(\mu_0^2)=23.73\pm 0.22$, $A_q=-119.94\pm 21.98$, $\mu_q=14.69\pm 2.22$
(with $\mu_0^2=R^2Q_0^2+m_\mathrm{eff}^2$)
and
\begin{equation}
\alpha_s^{(5)}(M_Z^2)=0.1177\genfrac{}{}{0pt}{}{+0.0027}{-0.0025},
\label{eq:as}
\end{equation}
which agrees very well with the current world average
\cite{ParticleDataGroup:2026mpi}.
In addition, the average multiplicities $\langle n_h(Q_0^2)\rangle_q$ and $\langle n_h(Q_0^2)\rangle_g$ 
obtained in Ref.~\cite{Kotikov:2026meu} are in good agreement with the corresponding results of previous studies
\cite{Bolzoni:2013rsa,Kniehl:2017fix,Bolzoni:2012ii,Perez-Ramos:2013eba}.
The result for $\alpha_s^{(5)}(M_Z^2)$ given in~(\ref{eq:as}) is also consistent 
with the results obtained in~\cite{Bolzoni:2013rsa,Kniehl:2017fix,Bolzoni:2012ii},
although its central value is somewhat lower.

\begin{figure}
\centering
\includegraphics[scale=0.8,clip]{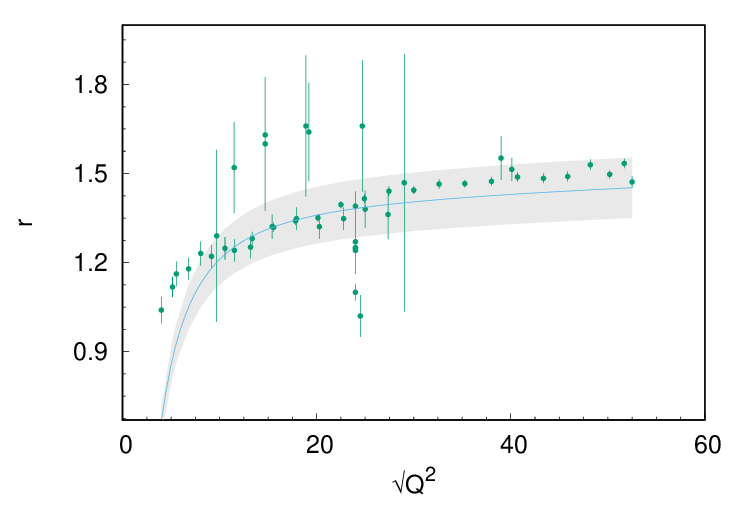}
\vskip -0.5cm
\caption{Comparison between our $\mathrm{NNNLO}_\mathrm{approx}+\mathrm{NNLL}$
prediction for $r(Q^2)$ and experimental data excluded from the fit.}
\label{fig:r}
\vskip -0.2cm
\end{figure}

In Fig.~2, we compare the prediction obtained in Ref.~\cite{Kotikov:2026meu} for the ratio $r(Q^2)$, 
using the multiplicities calculated with $R=0.4$,
\be
r(Q^2)=\frac{\langle n_h(Q^2)\rangle_g}{\langle n_h(Q^2)\rangle_q}=
\frac{D_g(\mu^2)}{D_q(\mu^2)+A_q(\mu)/(\mu+\mu_q)}\,,
\label{r}
\ee
with the experimental data compiled in Ref.~\cite{Bolzoni:2013rsa}, which were not included in our fits.
The uncertainty in $r(Q^2)$ is mainly due to the uncertainty in the quark multiplicities 
and is represented by the shaded band in Fig.~2.
Excluding from the considration the low $Q^2$ region, it is seen that agreement is satisfactory 
and supports the consistency of our analysis.
At low $Q^2$ values the experimental data for the multiplicities themselves and for their ratio 
appear to be mutually inconsistent.

This research was supported in part by the Russian
Science Foundation grant No. 25-22-00576.

\end{document}